\documentclass[12pt,letterpaper]{article}
\usepackage[top=0.85in,left=1in,footskip=0.5in,marginparwidth=2in]{geometry}
\usepackage{color}

\usepackage{comment}
\usepackage{amsmath,amssymb}
\usepackage{multirow}
\usepackage{url}

\usepackage{newtxtext,newtxmath}
\usepackage[T1]{fontenc}

\usepackage[numbers,sort]{natbib}

\usepackage{setspace}
\usepackage{booktabs}
\usepackage{threeparttable}
\usepackage{blkarray}

\usepackage{nameref,hyperref}
\usepackage{cleveref}
\usepackage[right]{lineno}

\usepackage{microtype}

\raggedright
\usepackage{changepage}

\usepackage[aboveskip=1pt,labelfont=bf,labelsep=period,singlelinecheck=off]{caption}

\makeatletter
\renewcommand{\@biblabel}[1]{\quad#1.}
\makeatother

\usepackage{lastpage,fancyhdr,graphicx}
\usepackage{epstopdf}
\renewcommand{\footrule}{\hrule height 2pt \vspace{2mm}}
\fancyheadoffset[L]{2.25in}
\fancyfootoffset[L]{2.25in}

\usepackage{color}
\usepackage{soul}

\definecolor{Gray}{gray}{.25}

\usepackage{graphicx}

\usepackage{sidecap}
\usepackage{ragged2e}

\usepackage{wrapfig}
\usepackage[pscoord]{eso-pic}
\usepackage[fulladjust]{marginnote}
\reversemarginpar

\usepackage{verbatim}
\usepackage{algorithm}
\usepackage{algorithmic}

\newcommand{\Rmnum}[1]{\uppercase\expandafter{\romannumeral #1}}

\newcommand{\algcall}[2]{\textsc{#1}(#2)}
\DeclareMathOperator*{\argmin}{arg\,min}
\DeclareMathOperator*{\argmax}{arg\,max}

\hypersetup{
hidelinks
}
\newcommand{\keywords}[1]{
\begin{flushleft}
\textbf{Keywords:} #1
\end{flushleft}
}

\begin{document}
\pagestyle{plain}
\pagestyle{myheadings}
\fancyhf{}
\rfoot{\thepage/\pageref{LastPage}}
\renewcommand{\footrule}{\hrule height 2pt \vspace{2mm}}
\fancyheadoffset[L]{2.25in}
\fancyfootoffset[L]{2.25in}
\vspace*{0.35in}

\begin{center}
{\Large
\textbf\newline{GRGreP: Pruning Gene Modification Strategies for Growth-Coupled Production via Tseitin Transformation and Rank-Guided Greedy Search} 
}
\newline
\\
Yier Ma$^{1,2}$, Takeyuki Tamura$^{1,2}$ \\
\end{center}

\begin{flushleft}
$^1$Bioinformatics Center, Institute for Chemical Research,
Kyoto University, Kyoto, Japan \\
$^2$Graduate School of Informatics, Kyoto University, Kyoto, Japan \\
\texttt{Email: mayier@kuicr.kyoto-u.ac.jp, tamura@kuicr.kyoto-u.ac.jp}
\end{flushleft}
\bigskip

\justifying
\section*{Abstract}
Growth-coupled production (GCP) linking cellular growth to target synthesis is able to enhance strain stability and productivity. Constraint-based computational methods can identify gene deletions for GCP, but often yield large intervention sets that increase experimental cost and complexity. 
While existing tools can reduce deletion strategy size, compressing gene addition strategies remains an important challenge.

In this study, we present GRGreP, a two-stage framework for pruning gene modification strategies in growth-coupled production design. 
GRGreP employs a Tseitin transformation-based logical reformulation of gene-protein-reaction relationships to efficiently identify redundant genetic interventions. 
Candidate retained genes are then prioritized according to their estimated contribution to growth coupling, and an ordered greedy search is iteratively applied to eliminate dispensable deletions while preserving the desired GCP phenotype. 
Compared with exhaustive reduction approaches, the proposed framework achieves higher computational efficiency and scalability for genome-scale metabolic models.

Benchmark analyses across multiple GCP scenarios demonstrate that GRGreP consistently generates more compact gene modification strategies while maintaining comparable growth rates, production capabilities, and coupling strengths. 
The results indicate that integrating logical simplification with gene rank-guided greedy pruning is an effective approach for identifying experimentally feasible and biologically interpretable intervention strategies. 
GRGreP provides a practical tool for refining computational strain designs and facilitating their implementation in metabolic engineering applications.

\keywords{Integer linear programming, Constraint optimization, Constraint-based metabolic modeling, Computational strain design}

\section{Introduction}
Microbial cell factories (MCF) are central to biomanufacturing, capable of sustainably producing chemicals, fuels, and pharmaceuticals using renewable raw materials \cite{chaudhary2024microbial, milessi2025native}.  
However, there exists an inherent conflict between cell growth and product synthesis in microbial cells.  
The redirection of metabolic flux and cellular resources towards non-biomass pathways can impose a significant metabolic burden, often resulting in impaired growth, decreased productivity, and ultimately weakening the robustness of the production process \cite{beentjes2026going, vogeleer2024metabolic}.   
Therefore, achieving stable production of target metabolite remains a key constraint.
To address this challenge, growth-coupled production (GCP) has emerged as a common strain design paradigm \cite{toya2024coupling}. 
By strategically readjusting the cellular metabolism, GCP makes the synthesis of target products a prerequisite for cell growth and survival \cite{hummler2025resolving, schulz2026escherichia}.  
This is typically achieved by adjusting cellular metabolic pathways through gene deletion or addition \cite{ma2025ratgene}.
This strategy, which combines cellular adaptability with production objectives, effectively promotes a dynamic cycle of growth and synthesis, and holds promise for achieving robust industrial biomanufacturing \cite{hummler2025resolving}.

With the development of genome-scale metabolic models (GEMs) for numerous microorganisms and the introduction of mathematical metabolic modeling, quantifying key features of metabolic systems, such as the design of metabolic networks for GCPs, has become progressively more practical via computational methods.
In GEMs, reactions are classified into internal and external reactions. 
Internal reactions simultaneously produce and consume metabolites, while external reactions either consume or produce metabolites. 
For each reaction rate, lower and upper bounds are provided, with negative values being allowed for reversible reactions. 
Stoichiometry defines the coefficient relationships between reactants and products in chemical equations, revealing the number of molecules each compound contributes to a reaction.
Gene-protein-reaction (GPR) associations describe the relationships among genes, proteins, and reactions within metabolic networks \cite{maranas2016optimization}. 
Specifically, they represent the mechanism by which genes encode enzymes responsible for catalyzing biochemical reactions.

Mathematical modeling of metabolism is mainly divided into two approaches: kinetic modeling and constraint-based modeling \cite{maranas2016optimization, nielsen2017systems, yasemi2021modelling}.
Kinetic modeling captures dynamic changes in metabolite concentrations by incorporating parameters such as enzyme expression into nonlinear ordinary differential equations (ODEs) \cite{nielsen2017systems}.
While this approach provides a detailed characterization of metabolic dynamics, it is typically restricted to small-scale systems because of computational complexity and limited experimental data \cite{maranas2016optimization, kadir2010modeling, khodayari2014kinetic}.
Constraint-based modeling applies the steady-state assumption to represent metabolic reactions linearly, greatly reducing complexity \cite{kim2012recent, feist2007genome}.
The steady-state assumption maintains the concentration of a compound constant based on the stoichiometry \cite{gombert2000mathematical, fleming2012mass}.
This simplification allows scaling up to the genome level and expanding their potential use in designing metabolic networks for GCPs \cite{orth2010reconstruction, orth2011comprehensive}.

Flux balance analysis (FBA) is one of the most widely used constraint-based modeling methods and serves as a core framework for designing metabolic networks for GCPs\cite{orth2010flux}. 
FBA estimates metabolic flux distributions using GEMs by assuming that cells follow specific biological objectives such as cell growth\cite{orth2010flux}. 
As a result, many algorithms have been developed based on FBA to design metabolic networks for GCPs.
A bilevel programming framework called Optknock was made available for locating knockout strategies \cite{burgard2003optknock}. Various methods based on this bilevel optimization have been proposed subsequently \cite{patil2005evolutionary,pharkya2004optstrain,ranganathan2010optforce}. 
FastPros offers a unique screening technique in which the potential of a given reaction knockout for the synthesis of a particular metabolite is assessed by the shadow pricing of the constraint in the flux balance analysis \cite{ohno2014fastpros}. 
GridProd is a grid-based optimization framework that separates the constraint space of the problem into grids and searches for potential deletion strategies in the subspaces \cite{tamura2018grid}. 
Based on this separating-based optimization framework, several methods have been proposed to explore the design of metabolic networks in different conditions \cite{tamura2021efficient,ma2021dynamic}.

Although most existing approaches primarily emphasize identification of strategies for GCPs while paying insufficient attention to the optimization of strategy size, they often yield strategies that are too large in size, with limited practical feasibility.
To address this issue, a few methods have been proposed for strategy size reduction.
Among them, TrimGdel utilizes a two-step pruning approach to streamline gene knockout strategies \cite{tamura2022trimming}. 
In the first step, the minimum gene knockout strategy is identified under a given strategy satisfying GCP by imposing constraints on all GPR associations across the entire network. 
In the second step, genes are iteratively attempted to be removed from the strategy until no further reduction is possible. 
However, this method is incapable of pruning strategies that involve gene addition strategies. 
In contrast, the approach for size reduction proposed by RatGene is effective for both gene deletion and addition strategies \cite{ma2025ratgene}. 
Nevertheless, this approach is computationally demanding due to constructing reaction-wise constraints for different strategies.
To overcome this limitation, it is necessary to develop an efficient method capable of reducing the sizes of both gene deletion and addition strategies for GCPs.

In this study, we introduce GRGreP (Gene Rank-guided Greedy Pruning), a two-stage framework designed to prune gene modification strategies for GCPs via Tseitin transformation and rank-guided greedy search. 
By reformulating GPR logic via the Tseitin transformation, the framework systematically identifies redundant genetic interventions in a given strategy. 
Then, four specifically designed gene ranks are aggregated into a singular gene ranking by an approximate algorithm for Kemeny rank aggregation. 
Guided by this aggregated ranking, an ordered greedy search is employed to eliminate unnecessary genes in modification strategies.
Computational experiments were performed using representative constraint-based models.
The results indicate that the proposed framework effectively reduces the sizes of gene modification strategies while maintaining a comparable computational time.

\section{Preliminaries}\label{sec:prelim}
\subsection{Constraint-based Metabolic Network}
\begin{figure*}[htbp]
    \centering
    \includegraphics[scale=0.4, trim={0cm 0.5cm 0cm 0.5cm}, clip]{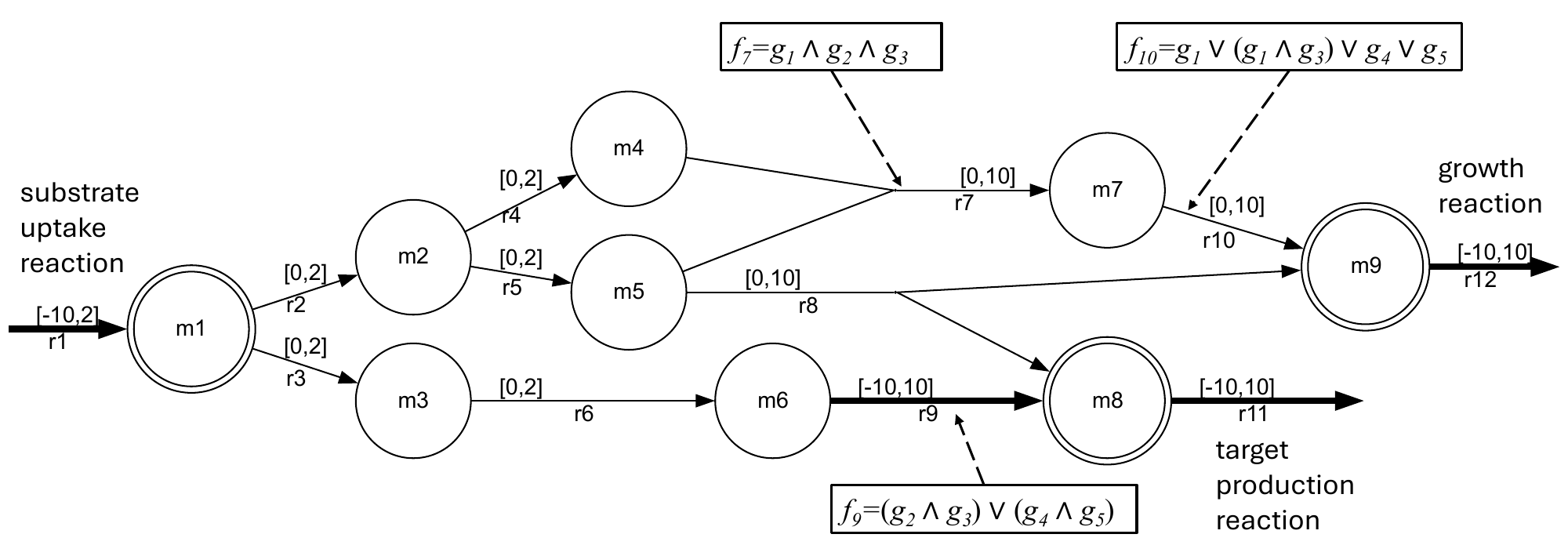}
    \caption{An example of a constraint-based metabolic network. $r_1$ to $r_{12}$ are reactions, $m_1$ to $m_9$ are metabolites and $g_1$ to $g_5$ are genes. The intervals marked next to reactions are the lower and upper bounds for reactions. A negative lower bound indicates a reversible reaction. Three valid GPR associations are embedded in this network. $r_1$ corresponds to the substrate uptake reaction, $r_{12}$ to the growth reaction. $m_8$ is defined as the key metabolite, and $r_{11}$ is the target production reaction for its production.}
    \label{fig1}
\end{figure*}

A constraint-based metabolic network is specified as $N = \{R, M, S, G, F, LB, UB\}$, which comprises three core elements along with their mutual interactions, namely \textbf{reactions} $R$, \textbf{metabolites} $M$, and \textbf{genes} $G$.
Under such a framework, $S$ and $F$ stand for a \textbf{stoichiometric matrix} and a collection of \textbf{GPR} associations, respectively.
$LB$ and $UB$ refer to the collections of \textbf{lower bounds} and \textbf{upper bounds} for the rates belonging to reactions $R$.
Reactions within set $R$ can be divided into reversible and irreversible types. 
The stoichiometric details of the network are recorded in $S$, whose dimension is $m \times n$.
Here, $m$ and $n$ denote the total count of metabolites and reactions separately.
Every entry $s_{j,i}$ in this matrix denotes the coefficient for metabolite $m_j$ inside reaction $r_i$.
When $s_{j,i}$ takes a positive value, it means $r_i$ generates $m_j$; a negative $s_{j,i}$ signifies the consumption of $m_j$, while a zero value implies that $m_j$ does not participate in $r_i$.
The biomass reaction $r_{biomass}$ functions to yield all essential metabolites required for cell growth.
The target production reaction $r_{target}$ serves to generate the metabolite of interest.
An example network is shown in Fig.~\ref{fig1} to demonstrate the above concepts.

\subsection{Growth-coupled Production}
The steady-state assumption describes a condition under which the concentration of a metabolite is dynamically balanced over time.
For an entire metabolic network, this assumption ensures that the concentrations of all metabolites remain stable.
$S \cdot x =0$ denotes this steady-state constraint. 
$x$ is a vector that correspond to the rates of all reaction variables. 
Let $x_i$ be the continuous variable denoting the rate of reaction $r_i$.
In particular, $x_{biomass}$ and $x_{target}$ are two variables denoting the rates of the biomass reaction and the target production reaction, respectively.
Let $y_k$ be the binary variable representing the presence of gene $g_k$.
A knockout strategy $K$ is a binary assignment defined over the gene set $G$. 
Under $K$, $y_k = 0$ indicates that gene $g_k$ is knocked out, whereas $y_k = 1$ indicates that gene $g_k$ is expressed.
Form the following linear programming (LP) problem $P_1$ based on $K$:
\begin{align}
    & max \quad x_{biomass} \\ 
    & s.t. \quad S \cdot x = 0 \nonumber \\
    & \quad \quad p_i \cdot lb_i \leq x_i \leq p_i \cdot ub_i \nonumber  \\
    & \quad \quad p_i = f_i(K) \nonumber 
\end{align}
Let $v_{biomass}$ denote the optimal objective value obtained from problem $P_1$, representing the optimal reaction rate for biomass formation.
Then we construct the following LP problem $P_2$:
\begin{align}
    & min \quad x_{target} \\ 
    & s.t. \quad S \cdot x = 0 \nonumber \\
    & \quad \quad p_i \cdot lb_i \leq x_i \leq p_i \cdot ub_i, \quad i \neq biomass \nonumber  \\
    & \quad \quad  x_{biomass} = v_{biomass} \nonumber  \\
    & \quad \quad p_i = f_i(K) \nonumber
\end{align}
Let $v_{target}$ denote a solution of problem $P_2$. 
If both $v_{biomass}$ and $v_{target}$ are greater than the preset thresholds, we refer to deletion strategy $K$ as achieving growth-coupled production under this condition. 
We denote $K$ achieving GCP as $\mathcal{GCP}(K)=True$.

\section{Method}\label{sec:method}
GRGreP is a two-stage framework aimed to pruning gene modification strategies for GCPs. 
Given an assignment $K$ of genes $G$ as a modification strategy. 
$K$ satisfies $y_k = 0 $ for gene silencing and $y_k = 1 $ for gene expression.
In this study, we aim at minimizing the number of $y_k=0$ (or maximizing in the case of the addition problem). 
Subsection \ref{method:tt} elaborates on the global pruning of the first stage by utilizing Tseitin Transformation. 
Subsection \ref{method:rank} and Subsection \ref{method:aggregate} describe five designed gene rankings and the ranking aggregation algorithm, respectively. 
Subsection \ref{method:greedy} demonstrates the rank-guided greedy pruning of the second stage.

\subsection{Global Pruning by Tseitin Transformation-based GPR Association Constraints}\label{method:tt}
The Tseitin (or Tseytin) transformation can efficiently convert any propositional logic formula into an equisatisfiable Conjunctive Normal Form (CNF) formula by introducing new variables for subformulas \cite{tseitin1983complexity}.
This approach avoids exponential growth, with its scale expanding linearly relative to the size of the original formula \cite{prestwich2009cnf}.
This transformation substitutes strict logical equivalence with equisatisfiability, which is sufficient to determine the satisfiability of a formula \cite{11293728}.
Consider two basic operators which are common in GPR associations, and their transformation rules are given below. \\
\begin{align}
    &\mathcal{T}(a \land b) := (\tau \rightarrow a \land b) \land (a \land b \rightarrow \tau) \nonumber \\ 
    &CNF(\mathcal{T}(a \land b)) := (\neg \tau \lor a) \land (\neg \tau \lor b) \land (\neg a \lor \neg b \lor \tau) \\
    &\mathcal{T}(a \lor b) := (\tau \rightarrow a \lor b) \land (a \lor b \rightarrow \tau) \nonumber \\ 
    &CNF(\mathcal{T}(a \lor b)) := (\neg a \lor \tau) \land (\neg b \lor \tau) \land (\neg \tau \lor a \lor b) 
\end{align}
$\tau$ and $CNF(\cdot)$ denote the new variable and the CNF of a Boolean formula, respectively.
Through the above transformation, a GPR association $f_i(G)$ can be represented as an expression in CNF formula. 
Then, the constraint is formulated by ensuring the satisfiability of the expression, meaning that every clause within $CNF(\mathcal{T}(f_i(G)))$ evaluates to true.
To better illustrate this definition, use $f_7 = g_1 \land g_2 \land g_3 $ in Fig.\ref{fig1} as an example.
\begin{align}
    CNF(\mathcal{T}(f_7)) = &(\neg p_7 \lor g_1) \land (\neg p_7 \lor g_2) \land \nonumber \\
    &(\neg p_7 \lor g_3) \land (\neg g_1 \lor \neg g_2 \lor \neg g_3 \lor p_7) \nonumber
\end{align}
Corresponding constraint of an optimization problem for satisfiability (SAT): $CNF(\mathcal{T}(f_7))=true$ is given below.
\begin{align}
     g_1 + g_2 + g_3 - p_7 &\leq 2 \nonumber \\
     p_7 - g_1 &\leq 0 \nonumber \\
     p_7 - g_2 &\leq 0 \nonumber \\
     p_7 - g_3 &\leq 0 \nonumber
\end{align}
Finally, the mixed integer programming (MIP) problem to be solved for global pruning of $K$ in the first stage is as follows.
\begin{align}
    & max \quad \sum g_k \\ 
    \algcall{OptK}{K, N} \triangleq \quad & s.t. \quad \{p_i, a_j, g_k\} \models CNF(\mathcal{T}(f_i(G))) \nonumber \\
    & \quad \quad p_i = f_i(K) \nonumber
\end{align}
The objective function is to minimize $\sum g_k$ in the case of the addition problem.
$N$ denotes a constraint-based metabolic network.
$a_j$ denotes an auxiliary variable representing any subformula in GPR associations.
The solution $K^{'}$ to this MIP problem is used as the input modification strategy for the second stage.

\subsection{Gene Ranking Strategies}\label{method:rank}
To prioritize genes using existing information, we adopt four scoring schemes that exploit GPR associations and topological features \cite{ma2025gene}. 
As Boolean functions, GPR associations formalize the combinatorial logic linking gene products to reaction fluxes. 
Beyond enabling genome integration into metabolic networks, such formulations serve to quantify the individual influence of each gene. 
Table~\ref{t:math} provides an overview of all four strategies, which will be discussed in detail from subsubsection \ref{sub:start} to \ref{sub:end}.
\begin{table}[htbp]
\footnotesize
\captionsetup{justification=centering}
\caption{Gene Ranking strategies Summary}\label{t:math}
\centering
\begin{tabular}{@{}c@{}c@{}c@{}c@{}}
\hline
ID & Name & Definition & Eq. ID\\
\hline
St1 \quad & frequency \quad & $\sum_{i=1}^{n}1_{U(f_i)}(g_k)/|F|$& (\ref{e:f})  \\
St2 \quad & logic \quad & $\sum_{i=1}^{n}Score_{logic}^{f_i}(g_k)$& (\ref{e:l})   \\
St3 \quad & degree \quad & $\sum_{i=1}^{n}Score_{logic}^{f_i}(g_k)  deg(r_i)$& (\ref{e:de})  \\
St4 \quad & revdegree \quad & $\sum_{i=1}^{n}Score_{logic}^{f_i}(g_k)  deg(r_i) rev(r_i)$& (\ref{e:rde})  \\ 
\hline
\end{tabular}
\end{table}

\subsubsection{Strategy of Frequency}\label{sub:start}
First define a gene importance metric based on occurrence frequency, which measures each gene's presence in a given GPR rule. 
Define an indicator function $1_{S}(x):S \rightarrow \{0,1\}$ as:
\begin{align}
    & 1_{U(f_i)}(g_k) := \begin{cases} 1 & if \, g_k \in U(f_i) \\ 0 & if \, g_k \notin U(f_i)   \end{cases}
\end{align}
$S$ is a multi-set that might include $x$. Subsequently, quantify the number of GPR associations in which a gene $g_k$ appears and determine the second strategy for gene importance $Score_{frequency}$ as:
\begin{align}
    & Score_{frequency}(g_k) := \sum_{i=1}^{n}1_{U(f_i)}(g_k)/|F| \label{e:f}
\end{align}

\subsubsection{Strategy of Boolean Logic}
The foregoing strategy treats genes within each GPR rule merely as a simple set, ignoring the embedded Boolean logic. 
To address this limitation, we propose a gene‑importance scheme that explicitly accounts for these logical relationships. 
Each GPR rule is initially assigned a base value $\beta$. 
For an AND‑connected rule $f_i$, the entire expression evaluates to 0 if any clause is 0, so each clause equally influences $f_i$. Conversely, for OR‑connected clauses, $f_i=0$ occurs only when all clauses are 0.
Hence, all clauses jointly determine $f_i$ and share $\beta$. 
Let $\lambda_i$ denote the number of clauses in an OR connection. When $(f_i$ is controlled by a single gene, that gene receives the full $\beta$:
\begin{align}
    & Score_{logic}^{f_i}(C_h) := \beta \quad if \, f_i = \bigwedge_{h=1}^{\lambda_i} C_h \label{e:2} \\
    & Score_{logic}^{f_i}(C_h) := \frac{\beta}{\lambda_i} \quad if \, f_i = \bigvee_{h=1}^{\lambda_i} C_h \\
    & Score_{logic}^{f_i}(g_k) := \beta \quad if \, f_i = g_k \label{e:3}
\end{align}
However, the hierarchical nesting of multiple clauses within $f_i$ complicates the logical structure of its literals, making direct derivation of gene importance from primary clauses non-trivial. 
To tackle this, we use the recursive function \algcall{RecurScore}{$f_i$, $g_k$, $\beta$} to compute $Score_{logic}^{f_i}(g_k)$ for each $g_k$. 
This score quantifies the importance of gene $g_k$ in GPR rule $f_i$ given a basis $\beta$, following the principles in (\ref{e:2})–(\ref{e:3}). 
The second strategy then sums these scores across the entire metabolic network as:
\begin{align}
     Score_{logic}(g_k) &:= \sum_{i=1}^{n}Score_{logic}^{f_i}(g_k) \nonumber \\ 
    &= \sum_{i=1}^{n}\algcall{RecurScore}{f_i, g_k, \beta} \label{e:l}
\end{align}
\begin{align}
    &\algcall{RecurScore}{f_i, g_k, \beta} := \nonumber \\
    &\begin{cases}
    0 & if \, g_k \notin U(f_i), \\
    \beta & if \, f_i = g_k, \\
    \sum_{h=1}^{\lambda_i}\algcall{RecurScore}{C_h, g_k, \beta} & if \,  f_i = \bigwedge_{h=1}^{\lambda_i} C_h \\
    \sum_{h=1}^{\lambda_i}\algcall{RecurScore}{C_h, g_k, \frac{\beta}{\lambda_i}} & if \,  f_i = \bigvee_{h=1}^{\lambda_i} C_h 
    \end{cases} \label{algo1}
\end{align}
where $\lambda_i$ is the number of clauses in $f_i$.

\subsubsection{Strategy of Degree}
The third strategy incorporates the degree of each reaction node, where a higher degree implies involvement in more metabolic pathways. 
Perturbing such a node thus risks undermining network integrity, reflecting its topological significance. 
We define the in‑degree, out‑degree, and total degree of reaction $r_i$ as follows:
\begin{align}
    \begin{cases}
    & deg^+(r_i):=|\{ s_{i,j} \, | \, s_{i,j} < 0, \, i=1,2,...,q \}| \\
    & deg^-(r_i):=|\{ s_{i,j} \, | \, s_{i,j} > 0, \, i=1,2,...,q \}| \\
    & deg(r_i):=deg^+(r_i)+deg^-(r_i)
    \end{cases}
\end{align}
where $s_{i,j}$ is the entity of the stoichiometric matrix $S$. 
Then the sum of weighted scores of $Score_{degree}$ is defined as the gene importance for $g_k$:
\begin{align}
    & Score_{degree}(g_k) :=\sum_{i=1}^{n}Score_{logic}^{f_i}(g_k) \cdot deg(r_i) \label{e:de}
\end{align}

\subsubsection{Strategies of Combined Reversibility with Degree}\label{sub:end}
As illustrated in Fig. \ref{fig1}, reactions are categorized by reversibility: reversible ones, capable of proceeding in both directions, participate in more metabolic pathways than irreversible ones and thus carry greater importance. 
On this basis, we introduce the following definitions.
\begin{align}
    & rev(r_i) := \begin{cases} 1 & if \, r_i \in irreversible \; reactions \\ 2 & if \, r_i \in reversible \; reactions   \end{cases} \label{e:rde}
\end{align}
By combining the property of reversibility with the structural characteristic mentioned above, namely degree, we can derive the following fourth evaluation strategy for gene importance:
\begin{align}
    & Score_{revdegree}(g_k) :=\sum_{i=1}^{n}Score_{logic}^{f_i}(g_k) \cdot deg(r_i) \cdot rev(r_i)
\end{align}

\subsection{Kemeny Rank Aggregation}\label{method:aggregate}
To aggregate the five gene rankings into a single ranking, Kemeny rank aggregation is introduced. 
Kemeny rank aggregation minimizes the Kendall-tau distance of the output ranking to all input $N$ rankings \cite{boehmer2026rank}. 
Kendall-tau distance is the number of candidate pairs on which they disagree between two rankings \cite{kemeny1959mathematics}.
The Kemeny ranking has the minimal average swap distance to all candidate rankings.
However, the Kemeny rank aggregation exhibits notably high computational complexity.
Computing the Kemeny ranking has been proved to be NP-hard for $N=3$, and every even $N>3$ \cite{dwork2001rank, peters2026kemeny}.
Even verifying if a ranking is indeed a Kemeny ranking is coNP-hard \cite{fitzsimmons2021kemeny}.
Therefore, in this study, we use an approximate algorithm to generate the Kemeny ranking. 
It is calculated approximately by iteratively sampling with Monte Carlo and updating its Kendall-tau distance.

Given a set of $N$ rankings $\Pi$ over $l$ candidates $A$.
Each ranking is represented as a permutation $\pi^{\kappa}=(\pi^{\kappa}_1, \dots, \pi^{\kappa}_l)$ for $\kappa=1,\dots,N$, where $\pi^{\kappa}_i$ denotes the candidate at position $i$ in the $\kappa$-th ranking.
Define $\prec_\pi$ as the precedence relation over a ranking $\pi$.
$\alpha \prec_\pi \beta$ means candidate $\alpha$ preceding $\beta$ in ranking $\pi$.
The Kendall-tau distance between two rankings $\pi$ and $\pi^{'}$ over $A$ is:
\begin{align}
   KT(\pi,\pi^{'}) = | \{ (\alpha,\beta) \in A\times A \, | \, \alpha \prec_\pi \beta \land \beta \prec_{\pi^{'}} \alpha \} |
\end{align}
The Kemeny rank aggregation aims to find a ranking that minimizes the total pairwise disagreement with all input rankings:
\begin{align}
    Kemeny(\Pi) = \argmin_{\pi^{*}} \sum_{\kappa=1}^{N}KT(\pi^{\kappa},\pi^{*})
\end{align}

Our approximate algorithm solves this Kemeny rank aggregation problem through an iterative sampling approach that maintains a probability matrix over all input rankings.
It generates candidate rankings by sampling, followed by incremental local search with updates for adjacent swaps, and uses elite selection to iteratively refine the probability distribution until convergence.
It first constructs a pairwise preference matrix $W \in \mathbb{R}^{l\times l}$. Each entry denotes the number of rankings where $\alpha$ precedes $\beta$:
\begin{align}
    W_{\alpha\beta}=\sum_{\kappa=1}^{N} |\{ \pi^{\kappa} \, | \, \alpha \prec_{\pi^{\kappa}} \beta \}|
\end{align}
Define Kemeny score of a single ranking $\pi = (\pi_i, \dots, \pi_l)$ as the total number of pairwise aggrements between $\pi$ and all input rankings $\Pi$:
\begin{align}
    KS(\pi, \Pi) = \sum_{i=1}^{l-1}\sum_{j=i+1}^{l}W_{i,j}
\end{align}
Each entry $P_{i,j}$ of the probability matrix $P \in \mathbb{R}^{l\times l}$ represents the probability of placing candidate $i$ at position $j$.
Initially, $P_{i,j}=1$ for all $i$ and $j$.
Given this probability matrix $P$, a ranking $\pi$ is sampled sequentially.
Sampling follows Plackett-Luce distribution \cite{guiver2009bayesian}.
The candidate at position $t$ of this ranking $\pi$ is determined:
\begin{align}
    & \pi_t = \argmax_{i \in \mathcal{A}_t} \mathbb{P}(\pi_t|\mathcal{A}_t) \\
    & \mathbb{P}(\pi_t|\mathcal{A}_t)=\frac{P_{i,t}}{\sum_{j\in \mathcal{A}_t}P_{j,t}}
\end{align}
where $\mathcal{A}_t$ is the set of remaining candidates at position $t$.
The sampling process continues until all positions are filled, and produces a complete ranking $\pi$.
For each sampled ranking $\pi$, a local search procedure is applied to improve its Kemeny score $KS(\pi)$.
The key innovation is the $O(1)$ delta update for adjacent swaps.
For swapping adjacent elements at positions $i$ and $i+1$:
\begin{align}
    \delta=W_{\pi_{i+1},\pi_i} - W_{\pi_i,\pi_{i+1}}
\end{align}
The new score after swap is:
\begin{align}
    KS(\pi^{'}) = KS(\pi) + \delta
\end{align}
A swap is accepted if $\delta > 0$.
This process continues for a maximum of $\mathcal{K}_{max}$ iterations or until no improvement can be made.
The sampling and local search procedures are executed independently for $\mathcal{N}_s$ samples using parallel computation.
From the $\mathcal{N}_s$ samples, the top $\mathcal{N}_e$ samples are selected as elite rankings:
\begin{align}
    \xi = \{\pi^1,\pi^2,\dots,\pi^{\mathcal{N}_e}  \}
\end{align}
where $\pi^1,\pi^2,\dots,\pi^{\mathcal{N}_e}$ are sorted by decreasing Kemeny scores.
A new probability matrix $P^{new}$ is estimated from the elite rankings:
\begin{align}
    P^{new}_{i,j}=\frac{1}{\mathcal{N}_e}\sum_{\pi \in \xi}\mathbb{I}(\pi_j = i)
\end{align}
where $\mathbb{I}(\cdot)$ is the indicator function.
To ensure $P^{new}$ is doubly stochastic, Sinkhorn normalization is applied iteratively for both columns and rows \cite{adams2011ranking}:
\begin{align}
    \begin{cases}
    P^{new}_{i,j} \leftarrow \frac{P^{new}_{i,j}}{\sum_{k=1}^{l}P^{new}_{k,j}} (column \, normalization) \\
    P^{new}_{i,j} \leftarrow \frac{P^{new}_{i,j}}{\sum_{k=1}^{l}P^{new}_{i,k}} (row \, normalization)
    \end{cases}
\end{align}
To balance exploration and exploitation, the probability matrix is updated using exponential smoothing:
\begin{align}
    P^{t} = \alpha P^{new} + (1-\alpha)P^{(t-1)}
\end{align}
where $\alpha \in (0,1)$ is the learning rate, and $P^{(t)}$ denotes the probability matrix at iteration $t$. 
The algorithm monitors the entropy of the probability matrix:
\begin{align}
    H(P)=-\sum_{i=1}^{l}\sum_{j=1}^{l}P_{i,j}ln(P_{i,j}+\epsilon)
\end{align}
where $\epsilon=10^{-12}$ is added for numerical stability.
This algorithm terminates when $H(P) < \epsilon_{H}$.
$\epsilon_{H}$ is the entropy tolerance, and a low entropy indicates that the probability distribution has converged to a deterministic ranking.
The complete approximate Kemeny aggregation algorithm is summarized in the pseudo-code Algorithm~\ref{alg:rankagg}.

\begin{algorithm}[htbp]
\caption{Rank aggregation}
\label{alg:rankagg}
\begin{algorithmic}
\REQUIRE 
    $N$ gene rankings $\Pi$.
\ENSURE 
    Aggregated ranking $\pi^*$.
\STATE Initialize $P^{(0)} = \frac{1}{l} \mathbf{1} \mathbf{1}^T$
\FOR{$t \leftarrow 1$ to $T_{\max}$}
  \FOR{$s \leftarrow 1$ to $N_{\text{samples}}$}
    \STATE $\pi_s \sim \text{PlackettLuce}(P^{(t-1)})$
    \STATE $\pi_s \leftarrow \text{LocalSearch}(\pi_s)$
  \ENDFOR
  \STATE Sort $\{\pi_s\}$ by $f(\pi_s)$ descending
  \STATE Select elite set $E \leftarrow \{\pi_1, \dots, \pi_{N_{\text{elite}}}\}$
  \STATE Update $P_{\text{new}}$ from $E$
  \STATE $P_{\text{new}} \leftarrow \text{Normalization}(P_{\text{new}})$
  \STATE $P^{(t)} \leftarrow \alpha P_{\text{new}} + (1 - \alpha) P^{(t-1)}$
  \IF{$H(P^{(t)}) < \epsilon_{\text{tol}}$}
    \STATE \textbf{break}
  \ENDIF
\ENDFOR
\RETURN $\pi^* \leftarrow \arg\max_{\pi \in E} f(\pi)$

\STATE \textit{/* LocalSearch($\cdot$) function */} \\
\algcall{LocalSearch}{$\pi$}
  \FOR{$k \leftarrow 1$ to $K_{\max}$}
    \STATE $improved \gets \text{False}$
    \FOR{$i \leftarrow 1$ to $l-1$}
      \IF{$W_{\pi(i+1), \pi(i)} > W_{\pi(i), \pi(i+1)}$}
        \STATE Swap $\pi(i)$ and $\pi(i+1)$
        \STATE $improved \gets \text{True}$
      \ENDIF
    \ENDFOR
    \IF{not $improved$}
      \STATE \textbf{break}
    \ENDIF
  \ENDFOR
  \RETURN $\pi$
\end{algorithmic}
\end{algorithm}

\subsection{Rank-guided Greedy Pruning}\label{method:greedy}
Given the modification strategy $K^{*}$ solved by the first stage, the second stage aims to further prune the strategy by an iteratively rank-guided greedy search.
Assume we have the ranking of genes $g^{*}=\{g^{*}_1 \prec g^{*}_1 \dots \prec g^{*}_{|G|} \}$ calculated by our approximate rank aggregation algorithm.
In each iteration, extract genes $g^{*}_i$ sequentially from the aggregated ranking $g^{*}$. 
The corresponding value of $g^{*}_i$ in modification strategy $K^{*}$ must be 0 for the deletion case or 1 for the addition case. 
Otherwise, skip this gene and proceed to the next one. 
For each extracted gene, modify its value to 1 for the deletion case or 0 for the addition case, and subsequently update the modification strategy $K^{'}$:
\begin{align}
    \begin{cases}
    K^{*}_{new} = (K^{*}/\{g^{*}_i=0\}) \cup \{g^{*}_i=1\} (deletion \, case) \\
    K^{*}_{new} = (K^{*}/\{g^{*}_i=1\}) \cup \{g^{*}_i=0\} (addition \, case)
    \end{cases}
\end{align} 
Then, verify whether the updated modification $K^{*}_{new}$ satisfies GCP. 
If it does, retain the update. If not, refrain from updating $K^{*}$:
\begin{align}
    K^{*}=K^{*}_{new} \quad iff \quad \mathcal{GCP}(K^{*}_{new})=True
\end{align} 
At the end of each iteration, call $\algcall{OptK}{\cdot}$ to ensure minimal pruning under the current reaction modification strategy.
This stage terminates when the modification strategy $K^{*}$ remains unaltered after a complete iteration that traverses all genes.
The pseudo-code of the entire framework is displayed in Algorithm~\ref{alg:grgrep}.

\begin{algorithm}
\caption{GRGreP}
\label{alg:grgrep}
\begin{algorithmic}
    \REQUIRE 
        Modification strategy $K^{*}$, 
        ranked gene list $g^{*}$,
        and the constraint-based metabolic network $N^{*}$.
    \ENSURE 
        Pruned modification strategy $K^{'}$.
    \STATE Initialize $changed \leftarrow \text{True}$
    \STATE $K^{*} \leftarrow \algcall{OptK}{K^{*}, N^{*}}$
     \WHILE{$changed$}
        \STATE $changed \leftarrow \text{False}$
        \FOR{$i \leftarrow 1$ \TO $|g^{*}|$}
            \STATE Extract gene $g^{*}_i$
            \IF{$K^{*}(g^{*}_i) = 0$} 
            \STATE \textit{/* 1 for the addition case */}
                \STATE $K^{*}_{new} \leftarrow K^{*}$
                \STATE $K^{*}_{new}(g^{*}_i) \leftarrow 1$
                \STATE \textit{/*Flip from 1 to 0 for the addition case */}
                \IF{$\mathcal{GCP}(K^{*}_{new}) = \text{True}$}
                    \STATE $K^{*} \leftarrow K^{*}_{new}$
                    \STATE $changed \leftarrow \text{True}$
                \ENDIF
            \ENDIF
        \ENDFOR
        \STATE $K^{*} \leftarrow \algcall{OptK}{K^{*}, N^{*}}$
    \ENDWHILE
    \RETURN $K^{'} \leftarrow K^{*}$
\end{algorithmic}
\end{algorithm}

\section{Computational Experiments}\label{sec:comexp}
\subsection{Evaluation Framework}
Two well-established genome-scale metabolic models, iMM904 and iML1515, and a small metabolic model, e\_coli\_core, were utilized in this study.
iMM904 corresponds to \textit{Saccharomyces cerevisiae}. iML1515 and e\_coli\_core correspond to \textit{Escherichia coli}.
All modification strategies are derived from the results of the RatGene method \cite{ma2025ratgene}. 

Three metrics are adopted in this work: Size, Pruning efficiency, and Time.
Size refers to the average number of deletions or additions, which is denoted as $\mathcal{S}(x)$.
Assume the input strategy is $K^{*}$ and the output strategy is $K^{'}$.
Pruning efficiency for a single strategy characterizes the pruning capability:
\begin{align}
    Pruning \quad Eff. := 1-\frac{K^{'}}{K^{*}}
\end{align}
Pruning efficiency over a dataset is the average pruning efficiency of all strategies.
Time represents the average consumed computational time.

We adopt RatGene, TrimGdel, and the greedy search approach as baseline methods for both tasks on gene deletion and gene addition problems \cite{ma2025ratgene,tamura2022trimming}.
To investigate the effect of rank on experimental results, we treat the four strategies presented in Section~\ref{method:rank} as individual rankings. 
Meanwhile, the Borda method is also adopted as a comparative baseline. 
The Borda method aggregates rankings from the four strategies and assigns ordinal scores to each candidate: a higher-ranked candidate receives a higher score. 
For each gene, scores obtained across the four rankings are summed with weights.
In this study, we assign equal weights to four strategies.
Genes with larger scores achieve higher positions in the final Borda aggregated ranking.

To investigate the impact of the approximate algorithm on Kemeny ranking results, we compared several algorithms with different estimation strategies.
The Kemeny-mcce method samples positions sequentially from the probability matrix $P$. 
At each step, it normalizes the currently available items using column-wise normalization, and selects the next position via roulette selection based on the column probabilities. 
This method does not employ any local search.
In contrast, the Kemeny-hybrid method also performs position-by-position roulette sampling, but it incorporates a local search procedure. 
Specifically, only the top few elite samples undergo five adjacent swaps, and the normalization step uses Sinkhorn method for both row and column normalization.
Details of this two algorithms are available in the supplementary file.

All procedures for the computational experiments were performed on an Ubuntu 20.04 machine fitted with an AMD Ryzen Threadripper 3970X CPU operating at 3.70 GHz (32C/64T). 
IBM ILOG CPLEX 12.10, COBRA Toolbox 2022 and MATLAB R2019b constituted the underlying runtime environment.

\begin{table*}[htbp]
\centering
\footnotesize
\begin{threeparttable}
\captionsetup{justification=centering}
\caption{Performance Comparison for Gene Addition Problem}
\label{t1}
\begin{tabular}{ccccccc}
\toprule
Dataset & \multicolumn{3}{c}{iMM904} & \multicolumn{3}{c}{iML1515} \\
\cmidrule(lr){1-1} \cmidrule(lr){2-4} \cmidrule(lr){5-7}
Metrics & Size & Pruning efficiency & Time & Size & Pruning efficiency & Time \\
\midrule
RatGene & 71.79 & 63.14\% & 1.71 & 58.56 & 47.64\% & 24.33 \\
GreedySearch & 133.77 & 31.33\% & 204.56 & 71.86 & 35.75\% & 302.12 \\
GRGreP-S1\tnote{a} & 70.81 & 63.65\% & 0.29 & 58.26 & 47.91\% & 0.30 \\
\midrule
GRGreP & 58.55 & 69.94\% & 87.37 & 46.48 & 58.44\% & 187.27 \\
\bottomrule
\end{tabular}
\begin{tablenotes}
\item[a] GRGreP-S1 is GRGreP stage 1.
\end{tablenotes}
\end{threeparttable}
\end{table*}
\subsection{Gene Addition Problem}
Table ~\ref{t1} presents a quantitative comparison of the proposed GRGreP method against two baseline approaches, RatGene and GreedySearch, for the gene addition problem on two metabolic network datasets, iMM904 and iML1515. 

For the iMM904 dataset, GRGreP achieves the smallest model size of 58.55, significantly outperforming GreedySearch, which results in a size of 133.77. 
Correspondingly, GRGreP attains the highest pruning efficiency of 69.94\%, whereas GreedySearch only reaches 31.33\%. 
However, this superior pruning performance requires a computational time of 87.37 seconds, which is notably higher than the 1.71 seconds required by RatGene and the 0.29 seconds taken by its first-stage variant, GRGreP-S1. 
A similar trend is observed for the iML1515 dataset, where GRGreP yields a minimal size of 46.48 and the highest efficiency of 58.44\%, compared to the larger sizes and lower efficiencies reported for RatGene and GreedySearch. 
In this larger-scale scenario, the computational overhead of the complete GRGreP method increases substantially to 187.27 seconds, contrasting with the rapid computation times of 0.30 seconds for the stage-one variant. 

The intermediate performance of GRGreP-S1 illustrates a critical trade-off between speed and thoroughness. 
On both datasets, this stage-one variant consistently requires less than one second of computation time, while achieving model sizes and pruning efficiencies that are very close to the final results of the full GRGreP method. 
Despite the time cost incurred by the complete framework, the marked reduction in model size and the substantial improvement in pruning efficiency demonstrate the effectiveness of GRGreP in refining constraint-based metabolic networks.

\begin{table*}[htbp]
\centering
\tiny
\begin{threeparttable}
\captionsetup{justification=centering}
\caption{Performance Comparison for Gene Deletion Problem}
\label{t2}
\begin{tabular}{cccccccccc}
\toprule
Dataset & \multicolumn{3}{c}{e\_coli\_core} & \multicolumn{3}{c}{iMM904} & \multicolumn{3}{c}{iML1515} \\
\cmidrule(lr){1-1} \cmidrule(lr){2-4} \cmidrule(lr){5-7} \cmidrule(lr){8-10}
Metrics & Size & Pruning efficiency & Time & Size & Pruning efficiency & Time & Size & Pruning efficiency & Time\\
\midrule
RatGene & 49.67 & 25.58\% & 0.10 & 542.25 & 11.55\% & 2.29 & 905.96 & 6.48\% & 21.21 \\
GreedySearch & 17.74 & 73.42\% & 0.28 & 48.22 & 92.13\% & 266.07 & 133.35 & 86.24\% & 1306.63 \\
TrimGdel-S1\tnote{a} & 48.59 & 27.20\% & 1.13 & 534.92 & 12.75\% & 17.84 & 898.41 & 7.26\% & 47.36 \\
TrimGdel & 14.00 & 79.02\% & 0.58 & 43.07 & 92.97\% & 272.16 & 124.85 & 87.11\% & 1361.53 \\
GRGreP-S1 & 47.72 & 28.50\% & 0.04 & 530.70 & 13.44\% & 1.00 & 888.06 & 8.33\% & 2.74 \\
\midrule
GRGreP & 13.51 & 79.76\% & 0.33 & 41.88 & 93.17\% & 238.82 & 127.47 & 86.84\% & 1209.97 \\
\bottomrule
\end{tabular}
\begin{tablenotes}
\item[a] TrimGdel-S1 is TrimGdel step 1.
\end{tablenotes}
\end{threeparttable}
\end{table*}
\subsection{Gene Deletion Problem}
Table ~\ref{t2} presents a comparative performance analysis of GRGreP against established baseline methods for the gene deletion problem. 
The evaluation utilizes three metabolic network models of increasing complexity, specifically e\_coli\_core, iMM904, and iML1515. 

On the e\_coli\_core dataset, GRGreP achieves the most compact strategy size of 13.51, corresponding to a peak pruning efficiency of 79.76\%. 
This performance is comparable to TrimGdel, which yields a marginally larger size of 14.00, while both methods substantially outperform RatGene and the single-stage variants. Notably, GRGreP accomplishes this reduction with a computational time of only 0.33 seconds, significantly faster than TrimGdel's time of 0.58 seconds. 

For the iMM904 model, GRGreP demonstrates superior pruning capability, reducing the network size to 41.88 with an efficiency of 93.17\%. 
GreedySearch results in a larger size of 48.22 and a similar efficiency of 92.13\%. 
GRGreP also maintains a competitive advantage in computational speed, requiring 238.82 seconds compared to 266.07 seconds for GreedySearch. 
The baseline algorithm RatGene exhibits the poorest pruning performance on this dataset, resulting in a much larger size of 542.25. 

The performance benefits of GRGreP become particularly pronounced on the largest dataset, iML1515. 
In this scenario, GRGreP reduces the metabolic network to a size of 127.47 with an efficiency of 86.84\% as the second-best method. TrimGdel performs the best, with a result of 124.85 in size and an efficiency of 87.11\%. 
These results highlight the scalability of the proposed framework. 
The first-stage implementation, GRGreP-S1, demonstrates extreme computational efficiency across all three datasets, consistently requiring less than three seconds, although it inherently sacrifices the rigorous pruning performance achieved by the complete GRGreP algorithm.

\begin{table*}[htbp]
\centering
\begin{threeparttable}
\captionsetup{justification=centering}
\caption{Ablation Study on iMM904 dataset}
\label{t3}
\begin{tabular}{ccccc}
\toprule
Problem & \multicolumn{2}{c}{Addition Problem} & \multicolumn{2}{c}{Deletion Problem} \\
\cmidrule(lr){1-1} \cmidrule(lr){2-3} \cmidrule(lr){4-5}
Metrics & Size & Pruning efficiency & Size & Pruning efficiency\\
\midrule
GRGreP-S1 & 70.81 & 63.65\% & 530.70 & 13.44\% \\
GRGreP-S2-w/o-rank\tnote{a} & 59.13 & 69.64\% & 48.22 & 92.13\% \\
GRGreP-w/o-rank & 59.10 & 69.66\% & 42.53 & 93.06\% \\
\midrule
GRGreP & 58.55 & 69.94\% & 41.88 & 93.17\% \\
\bottomrule
\end{tabular}
\begin{tablenotes}
\item[a] GRGreP-S2 is GRGreP stage 2.
\end{tablenotes}
\end{threeparttable}
\end{table*}
\subsection{Ablation Study}
Table~\ref{t3} details the results of an ablation study conducted on the iMM904 dataset to elucidate the individual contributions of the algorithmic components within GRGreP.

For the addition problem, the first-stage variant GRGreP-S1 yields a model size of 70.81 and a pruning efficiency of 63.65\%. Introducing the second stage without the ranking mechanism, denoted as GRGreP-S2-w/o-rank, leads to an obvious performance enhancement, resulting in a smaller size of 59.13 and a higher efficiency of 69.64\%. However, the full implementation of GRGreP without the ranking component, as observed in GRGreP-w/o-rank, slightly improved performance, reducing the model size to 59.10 and increasing the efficiency to 69.66\%. 

A similar pattern is observed in the gene deletion problem, where GRGreP-S1 demonstrates suboptimal pruning with a resulting size of 530.70 and an efficiency of 13.44\%. The performance improves drastically for GRGreP-S2-w/o-rank, which achieves a size of 48.22 and an efficiency of 92.13\%. Although this represents a significant enhancement, it remains slightly inferior to the GRGreP-w/o-rank variant, which further reduces the model size to 42.53 and increases the efficiency to 93.06\%. 

Across both problem types, the complete GRGreP algorithm consistently attains the most compact modification strategies and the highest pruning efficiencies. These empirical results confirm the critical importance of the stage-wise structure and the ranking mechanism in maximizing the pruning capability of the proposed framework.

\section{Discussion and Conclusion}\label{sec:conc}
\begin{table}[htbp]
\centering
\begin{threeparttable}
\captionsetup{justification=centering}
\caption{Various Ranks on Performance for Gene Deletion Problem}
\label{t4}
\begin{tabular}{ccccc}
\toprule
Dataset & \multicolumn{2}{c}{e\_coli\_core} & \multicolumn{2}{c}{iMM904} \\
\cmidrule(lr){1-1} \cmidrule(lr){2-3} \cmidrule(lr){4-5}
Metrics & Size & Pruning Eff. & Size & Pruning Eff. \\
\midrule
St1\tnote{a} & 13.97 & 79.07\% & 41.75 & 93.19\% \\
St2 & 13.67 & 79.52\% & 41.84 & 93.18\% \\
St3 & 13.46 & 79.83\% & 42.27 & 93.11\% \\
St4 & 13.54 & 79.71\% & 42.05 & 93.14\% \\
Borda & 13.46 & 79.83\% & 42.24 & 93.11\% \\
Kemeny & 13.51 & 79.76\% & 41.88 & 93.17\% \\
\midrule
w/o-rank & 13.79 & 79.34\% & 42.53 & 93.06\% \\
\bottomrule
\end{tabular}
\begin{tablenotes}
\item[a] St1-4 represent four designed gene importance rank strategies.
\end{tablenotes}
\end{threeparttable}
\end{table}
\subsection{The Impact of Rankings}
Table~\ref{t4} presents a comparative analysis of various gene importance ranking strategies on the pruning performance for the gene deletion problem. 
The evaluation utilizes the e\_coli\_core and iMM904 datasets, comparing four specifically designed strategies denoted as St1 through St4 against two established aggregated rankings, Borda and Kemeny.

The results across both datasets demonstrate that all ranking strategies yield highly consistent performance. On the e\_coli\_core model, the resulting network sizes range narrowly from 13.46 to 13.97, with corresponding pruning efficiencies fluctuating between 79.07\% and 79.83\%. A similar convergence is observed on the iMM904 dataset, where the model sizes vary between 41.75 and 42.27, and the efficiencies remain tightly clustered around 93.11\% to 93.19\%. 

This minor variability suggests that the overall pruning capability of GRGreP is robust to the specific choice of ranking strategy. However, the Kemeny-GRGreP combination exhibits a slight advantage on the larger iMM904 network, achieving a reasonably good compact strategy with a final size of 41.88. In contrast, omitting the ranking mechanism entirely, as shown in the w/o-rank row, leads to noticeably inferior results, producing a larger network size of 42.53 on the iMM904 dataset. These findings indicate that while the precise ranking methodology can be flexible, the presence of an effective ranking component is essential for achieving the optimal reductions in metabolic network pruning tasks.

\begin{table}[htbp]
\centering
\begin{threeparttable}
\captionsetup{justification=centering}
\caption{Effect of Different Kemeny Ranking Approximation Algorithms on Performance}
\label{t5}
\begin{tabular}{ccccc}
\toprule
Problem & \multicolumn{2}{c}{Addition} & \multicolumn{2}{c}{Deletion} \\
\cmidrule(lr){1-1} \cmidrule(lr){2-3} \cmidrule(lr){4-5}
Metrics & Size & Pruning Eff. & Size & Pruning Eff. \\
\midrule
Kemeny-mcce & 58.55 & 69.94\% & 42.02 & 93.15\% \\
Kemeny-hybird & 58.51 & 69.96\% & 42.25 & 93.11\% \\
Kemeny-GRGreP & 58.55 & 69.94\% & 41.88 & 93.17\% \\
\bottomrule
\end{tabular}
\end{threeparttable}
\end{table}
\subsection{Estimation of the Kemeny Ranking}
Table~\ref{t5} investigates the influence of different approximation algorithms for the Kemeny ranking aggregation on the performance of the proposed pruning framework. The evaluation compares three distinct implementations, namely Kemeny-mcce, Kemeny-hybrid, and Kemeny-GRGreP, across both the gene addition and deletion problems using the iMM904 dataset.

The experimental results reveal that the specific choice of the approximation algorithm exerts a negligible effect on the final network size and pruning efficiency. For the addition problem, all three methods produce highly consistent outcomes, with model sizes of approximately 58.5 and pruning efficiencies tightly clustered around 69.95\%. Similarly, the deletion problem exhibits minimal performance variation, where the resulting sizes range from 41.88 to 42.25, and the corresponding efficiencies span a narrow interval between 93.11\% and 93.17\%. 

Notably, the Kemeny-GRGreP method yields the most compact strategies for the deletion task, achieving a final size of 41.88 and the highest efficiency of 93.17\%. However, the marginal differences observed across all methods indicate that the pruning algorithm is not highly sensitive to the specific Kemeny ranking aggregation technique employed. This suggests that the simpler or more readily available approximation strategies can be utilized without significantly compromising the quality of the final metabolic network reduction.

We analyze the computational complexity of three algorithmic variants. 
Let $T$ denote the number of iterations, $N$ the sample size per iteration, $M$ the number of input rankings, $K$ the number of local search sweeps, and $l$ the number of items to be ranked. 
Kemeny-mcce incurs a per-iteration cost of $\mathcal{O}(T \cdot N \cdot M \cdot l^2)$, where the dominant $\mathcal{O}(M \cdot l^2)$ term stems from computing the Kemeny cost for each sample through pairwise comparisons against all $M$ input rankings.
Kemeny-hybrid achieves a reduced per-iteration complexity of $\mathcal{O}(T \cdot N \cdot l^2)$ through precomputing the pairwise preference matrix $W$, which eliminates the linear dependence on $M$, while the selective local refinement on elite samples incurs only negligible overhead.
Kemeny-GRGreP incurs a per-iteration complexity of $\mathcal{O}(T \cdot N \cdot (M + K) \cdot l^2)$, combining the evaluation cost of Kemeny-mcce with the additional burden of exhaustive local search applied to every sample. 
However, this component introduced by local search does not fundamentally alter the overall complexity landscape, as the primary computational bottleneck remains the quadratic dependence on $l$ rather than on $M$ or $K$. 
Moreover, the local search process can optimize the running cost through parallel processing.
Given the significant improvement in solution quality achieved by full local refinement, this modest increase in computational cost is practically acceptable, particularly in scenarios where parallel computing resources are readily available.

\subsection{Conclusion}
In this study, we propose a two-stage framework to prune the modification strategy. 
The first stage can complete the initial pruning at a very fast speed, and has high efficiency to a certain extent. 
The second stage is able to prune efficiently within an acceptable time.
Our method can not only maintain the optimal performance on the addition problem, but also achieve good performance on the deletion problem. 
Moreover, we apply a ranking aggregation algorithm to aggregate four importance rankings of multiple genes. 
This ranking can improve the efficiency of greedy search, and it can take into account the advantages and disadvantages of every single ranking with a certain degree of robustness.


\bibliographystyle{unsrt}
\bibliography{document}

\end{document}